\documentclass[11pt,a4paper]{article}

\usepackage{iftex}

\usepackage{fontspec}
\IfFontExistsTF{Charis SIL}{\setmainfont{Charis SIL}}{%
  \IfFontExistsTF{Gentium Plus}{\setmainfont{Gentium Plus}}{%
    \IfFontExistsTF{Libertinus Serif}{\setmainfont{Libertinus Serif}}{%
      \IfFontExistsTF{DejaVu Serif}{\setmainfont{DejaVu Serif}}{}}}}

\usepackage[margin=1in]{geometry}
\usepackage{amsmath}
\usepackage{booktabs}
\usepackage{tabularx}
\usepackage{array}
\usepackage{enumitem}
\usepackage{xcolor}
\usepackage[round,sort]{natbib}
\usepackage[hyphens]{url}
\usepackage[colorlinks=true,linkcolor=blue!50!black,citecolor=blue!50!black,
            urlcolor=blue!50!black]{hyperref}

\setlist{itemsep=2pt,topsep=4pt}
\newcolumntype{Y}{>{\raggedright\arraybackslash}X}

\title{JML: A Large-Scale Fongbe Speech Corpus for\\ASR and Tonal Modeling}

\author{%
  Fréjus A. A. Laleye\textsuperscript{4}
  \and Gaëlle P. Gangbe\textsuperscript{2} \and Imane A. ADEOTI\textsuperscript{2} \and 
  Izzoudine M. L. Yahaya\textsuperscript{2} \and
  Fabroni B. Yoclounon\textsuperscript{5}
  \and Jean-Eudes D. Awanvoeke\textsuperscript{3}
  \and 
  Kevin Degila\textsuperscript{1} \and
  Ferdinand Sodokin\textsuperscript{3}  \and
  Anziz A. ADEHAN\textsuperscript{2} \and
  Mathieu SOGLONOU\textsuperscript{3} \and
  Marc-André Loko\textsuperscript{2} \and
  Mahuna Akplogan\textsuperscript{1}   
    \\[4pt]
  \textsuperscript{1}{Ministry of Digital Transformation and Innovation, Benin} \\
  \textsuperscript{2}{Agency for Information Systems and Digital
Affairs (ASIN), Benin} \\
 \textsuperscript{3}{Regional Digital Lab, Institute for Inclusive Digital Africa (IIDiA), Benin} \\
 \textsuperscript{5}{IamYourClounon, Benin} \\
  \textsuperscript{4}{Opscidia, France} \\ 
}

\begin{document}
\maketitle

\begin{abstract}
Fongbe is a tonal Gbe language spoken mainly in Benin, and it remains poorly
served by speech technology. Existing public resources total a few tens of
hours, and none was designed for studying tone at scale. We present a
large-scale Fongbe speech dataset built for automatic speech recognition and
tonal modeling. The corpus contains about 695 hours of speech through a web
platform, from 2,420 registered contributors across the twelve departments of
Benin, who describe photographs or say written French sentences in Fongbe. About
351 hours are transcribed with tone marks, and 159 validated hours, in the frozen
export used here, were checked by a second person. We describe
the collection protocol, the orthographic and tonal conventions, and the
Unicode normalization applied to transcripts. We report an audit of annotation
quality: before review, 25.6\% of written word forms occurred with more than one
tonal spelling and tone-mark density varied from 0.377 to 0.495 marks per vowel
across annotators; in the validated data the figures are 22.0\% and 0.455 to
0.491, and review changed more than a third of the utterances. We define splits disjoint on the speaker identifier and tone-aware evaluation metrics, discuss
what the measured tonal noise implies for training and evaluation, and outline
the planned release of the data.
\end{abstract}


\section{Introduction}
\label{sec:introduction}

It is often said that speech recognition is a solved problem. It is solved for
a small number of languages that have thousands of hours of transcribed
speech. For the others it has barely started: public speech data exist for
only 61 of Africa's more than 2,000 languages, and most of those 61 have less
than one hour \citep{joshi2020state,elmadany2025voice}.

Fongbe is one of the languages left out. Fongbe (Fon) is a Gbe language of the
Volta-Niger family, spoken mainly in southern Benin and also in Togo and
Nigeria, by about 8 millions speakers \cite{laleye2016first}. It is tonal: pitch distinguishes words
and grammatical constructions, and the national orthography marks tone with
diacritics \citep{lefebvre2002grammar}. Many of its speakers read neither
French nor written Fongbe. For them, speech is not one interface among
several. It is the only one. A voice service that mishears them is a service
they cannot use.

\paragraph{What is missing?} Models are not what is missing. Self-supervised
encoders pre-trained on hundreds of thousands of hours now cover more than a
thousand languages \citep{babu2022xlsr,pratap2024scaling}, and compact
variants centred on African languages exist
\citep{boito2024mhubert,alabi2024afrihubert}. It is tempting to conclude that
low-resource recognition has become a matter of fine-tuning a large model on a
few hours of speech. The evidence says otherwise. Without data in the target
language, the best multilingual recognizers average more than 75\% word error
rate on African test sets of the same survey. With twelve hours of read
Fongbe, a fine-tuned model reaches 9.48\% WER on its benchmark, and native
speakers then rate its transcriptions of real-world audio at 36.5 out of 100
\citep{adjovi2026speech}. The benchmark number is correct. It measures the
wrong thing.

Our position is simple. The limiting factor for Fongbe speech technology is
data, and more precisely three properties of data that no amount of
pre-training on other languages will supply.

\emph{The first is scale in the language itself.} Public Fongbe resources
total a few tens of hours. The ALFFA corpus supported the first continuous
recognizer with about ten hours of read speech \citep{laleye2016first}. FFSTC and
FFSTC~2 reach 61 hours, paired with French translations
\citep{kponou2024ffstc,kponou2025ffstc2}. The large multilingual collections
of recent years, such as WAXAL, do not include Fongbe \citep{diack2026waxal}.
One cannot adapt an encoder to a language with data one does not have.

\emph{The second is speech as people actually produce it.} Almost all
available Fongbe speech is read aloud or produced from written prompts. Nobody
asks a question about a land title, a weather forecast or a payment by reading
a sentence from a screen. A system trained and tested on read speech learns
read speech.

\emph{The third is tone, written reliably.} A child acquires the tones of
Fongbe from speech alone, years before seeing a diacritic. A recognizer has no
such luck. It learns tone only from what annotators write, and annotators do
not write it the same way: everyday written Fongbe often omits tone marks
altogether. A model trained on such transcripts either drops tone, which
leaves its output ambiguous, or learns an inconsistent target. The damage does
not stop at training. A tone error rate measured against inconsistent
references is not a measurement.

None of these three is an engineering detail. Each is a precondition for doing
the science. One cannot compare tonal models without tone-marked speech, and
one cannot trust the comparison without knowing how noisy the marks are.
Section~\ref{sec:bottlenecks} places these obstacles in the wider literature.

\paragraph{This paper.} We present a large-scale Fongbe speech dataset built
to remove these three obstacles. It was collected within \emph{Jaimemalangue}, a national program for Beninese languages, in which it supports
both research and voice applications released as digital public goods. Our
contributions are:

\begin{enumerate}
  \item \textbf{A corpus of about 695 hours of Fongbe speech}, collected
    through a web platform from 2,420 registered contributors across Benin, with
    a stable identifier for every recording session. Speakers formulate their
    own speech, from photographs or written French sentences. They do not read
    Fongbe text.
  \item \textbf{Tone-marked transcriptions with a documented review status}:
    about 351 hours transcribed, of which 159 validated hours, in the frozen
    export, were checked by a second person. The reliability of the rest is
    characterized rather than hidden.
  \item \textbf{An audit of tonal annotation quality}, which quantifies tonal
    variation across word forms and across annotators, and its effect on
    tone-sensitive evaluation.
  \item \textbf{A protocol for using the data}: splits disjoint on the speaker
    identifier and deduplicated, and metrics that score tone explicitly.
\end{enumerate}

We do not claim that the corpus is clean. We claim something more useful: we
know in what ways it is not, and we report them with numbers. Before review, a quarter of the
written word forms occurred with more than one tonal spelling, and annotators
differed by 31\% in how densely they marked tone. After review, a fifth of the
forms still do. A dataset paper that
hides such facts produces benchmarks that reward the imitation of annotators.
We would rather publish the noise and design the evaluation around it.

This paper describes data. It trains no systems, and quotes error rates only to audit the references:
claims about systems belong with the benchmark, where they can be reproduced.
It precedes the public release of the data. It gives the release, a
planned benchmark and a planned shared task a citable description to rest on.
Section~\ref{sec:related} reviews related work. Section~\ref{sec:creation}
describes how the data were collected and Section~\ref{sec:description} the
resulting corpus, its quality and the protocol for using it.
Section~\ref{sec:limitations} states the limitations, what they imply for
users, and the ethical considerations.
\section{Related Work}
\label{sec:related}
 
This section describes the speech resources that exist for African languages
and for Fongbe (Section~\ref{sec:resources}), states the five bottlenecks that
limit them (Section~\ref{sec:bottlenecks}), reviews the models built on them,
with attention to tone and to unreliable labels (Section~\ref{sec:models}),
and positions the present corpus (Section~\ref{sec:positioning}). Each corpus
is cited once, in Table~\ref{tab:african} or Table~\ref{tab:resources}, and is
referred to by name afterwards.
 
\subsection{Existing resources}
\label{sec:resources}
 
\paragraph{African languages.} Africa has more than 2,000 languages, and
\citet{joshi2020state} place most of them in the lowest classes of their
resource taxonomy. Two recent surveys of African speech recognition name data
scarcity as the first obstacle \citep{imam2025review,imam2025challenges}. The
corpora that exist fall into five families (Table~\ref{tab:african}).
 
\emph{Read and crowdsourced speech.} NCHLT recorded about 200 speakers reading
prompts in each of the eleven official languages of South Africa. Common Voice
relies on volunteers who read and validate sentences. NaijaVoices used
community-run recording of curated sentences for Hausa, Igbo and Yoruba.
AfriSpeech-200 gathers African-accented English. FLEURS offers read speech in
102 languages, 20 of them Sub-Saharan, and is the usual multilingual test bed;
it does not include Fongbe.
 
\emph{Religious and single-speaker recordings.} BibleTTS provides studio
recordings of one speaker per language reading the Bible. The labelled data
behind the MMS models come from similar readings of the New Testament
\citep{pratap2024scaling}.
 
\emph{Broadcast and radio archives.} The West African Radio Corpus gathers
untranscribed radio from Guinea. Zambezi Voice combines read speech with
untranscribed radio for Zambian languages. Kunkado draws Bambara speech from
Malian radio. Kallaama offers transcribed spontaneous speech on agriculture in
Wolof, Pulaar and Sereer.
 
\emph{Prompted spontaneous speech.} WAXAL elicited natural speech by asking
speakers to describe images, and added read speech for synthesis. The present
corpus belongs to this family.
 
\emph{Multilingual projects.} ALFFA collected read and broadcast speech for
Wolof, Fongbe, Swahili and Amharic.
 
\begin{table}[t]
\centering
\small
\begin{tabularx}{\textwidth}{@{}Y Y Y Y@{}}
\toprule
Corpus & Languages & Volume & Speech type \\
\midrule
ALFFA \citep{gauthier2016collecting} & 4, including Fongbe & about 59 h in total & Read, broadcast news \\
NCHLT \citep{barnard2014nchlt} & 11 (South Africa) & over 50 h per language & Read \\
Common Voice, African subset \citep{ardila2020common} & 21 & about 1,840 h, of which 1,354 h Kinyarwanda & Read, crowdsourced \\
FLEURS \citep{conneau2023fleurs} & 102, of which 20 Sub-Saharan & about 12 h per language & Read \\
BibleTTS \citep{meyer2022bibletts} & 10 & up to 86 h per language & Read Bible, single speaker \\
West African Radio Corpus \citep{doumbouya2021radio} & 10 (Guinea, incl.\ French) & about 144 h, untranscribed & Radio \\
Zambezi Voice \citep{sikasote2023zambezi} & 5 (Zambia) & 79 h transcribed, 525 h untranscribed & Read; radio \\
AfriSpeech-200 \citep{olatunji2023afrispeech} & African-accented English & 200 h, 2,463 speakers & Read \\
Kallaama \citep{gauthier2024kallaama} & 3 (Senegal) & 125 h & Spontaneous, agriculture \\
NaijaVoices \citep{emezue2025naijavoices} & 3 (Nigeria) & 1,838 h, 5,455 speakers & Read \\
Kunkado \citep{diarra2025kunkado} & Bambara & 161 h, of which 39 h corrected by humans & Radio \\
WAXAL \citep{diack2026waxal} & 24 & about 1,250 h (ASR), 235 h (TTS) & Image-prompted spontaneous; read \\
\bottomrule
\end{tabularx}
\caption{Representative speech corpora for African languages. Volumes for
ALFFA and Common Voice are those counted by \citet{elmadany2025voice}.}
\label{tab:african}
\end{table}
 
\paragraph{Fongbe.}
\label{sec:fongbe}
Public Fongbe resources grew from about ten hours to a few tens of hours in
ten years (Table~\ref{tab:resources}).
 
The first continuous speech recognition system for Fongbe was built within the
ALFFA project. Native speakers read about 1,500 everyday phrases, recorded at
16~kHz in a quiet environment with the LIG-Aikuma mobile application, for
10,402 segments and around 10 hours. Acoustic models were trained with Kaldi
on MFCC features, from monophone GMM/HMM systems to subspace GMMs with
discriminative training, and trigram language models with SRILM on about one
million words of text from websites, Bible translations and other documents.
The best system reached 44.04\% WER on tone-marked text. OkwuGbé later
trained end-to-end neural models for Fon and Igbo on this corpus
\citep{dossou2021okwugbe}. A second set of recordings with Fongbe transcripts
was released on Zenodo in 2022.
 
FFSTC assembled about 31 hours of Fongbe speech paired with French text. It
combines ALFFA recordings, sentences of the FFR translation corpus
\citep{dossou2020ffr}, and French sentences that participants translated
aloud on a web platform. Its baseline end-to-end systems reached BLEU scores
of 8.96 and 8.14. FFSTC~2 added 36 hours of read speech with Fongbe
transcripts, for 61 hours in total, and compared cascade and end-to-end
translation. The Fongbe-French pair entered the IWSLT 2025 low-resource track
on this basis \citep{kponou2025lia}.
 
\begin{table}[t]
\centering
\small
\begin{tabularx}{\textwidth}{@{}Y l Y Y@{}}
\toprule
Resource & Fongbe speech & Speech type & Annotation \\
\midrule
ALFFA Fongbe \citep{laleye2016first} & about 10 h & Read & Fongbe transcription \\
Fongbe Speech Dataset \citep{laleye2022fongbe} & about 3,979 recordings & Read, 13 participants (public description) & Fongbe transcription \\
FFSTC \citep{kponou2024ffstc} & about 31 h & Read and translated prompts & French translation \\
FFSTC~2 \citep{kponou2025ffstc2,kponou2025extending} & 61 h in total & Read prompts & Fongbe transcription and French translation \\
This work & about 695 h & Prompted by images and French sentences; formulated by the speaker & Tone-marked Fongbe transcription for about 351 h; 159 h validated by a second person \\
\bottomrule
\end{tabularx}
\caption{Speech resources for Fongbe.}
\label{tab:resources}
\end{table}
 
\subsection{Scientific bottlenecks}
\label{sec:bottlenecks}
 
Five bottlenecks limit these resources. They are numbered B1 to B5 and reused
in Section~\ref{sec:positioning}. For each one we give the evidence across
languages first, then the situation of Fongbe. All figures are taken from the
cited papers; shares and ratios are our own calculations from those figures.
 
\paragraph{B1. Too little transcribed speech, concentrated in a few
languages.} The transcribed speech available for African languages is small,
unevenly spread, and below what current models are known to need.
 
\emph{(a) The total is small and concentrated.} A recent survey counts 8,605
hours of public speech data for 61 African languages, of which 6,109 hours, in
42 languages, are transcribed for recognition \citep{elmadany2025voice}. Five
languages, Kinyarwanda, Hausa, Yoruba, Swahili and Igbo, hold 4,345 hours,
half of the total, while 35 of the 61 have less than fifty hours and 16 less
than one. Three corpora, NCHLT, NaijaVoices and Common Voice, supply 92\% of
the transcribed hours. For scale, Whisper was trained on 680,000 hours, of
which 117,000 cover 96 languages other than English
\citep{radford2023robust}, and the labelled data of MMS reach 1,107 languages
with an average of 32 training hours each.
 
\emph{(b) Volume does not follow the number of speakers.} In the survey, Oromo
has 34.6 hours for about 45 million speakers and Nigerian Pidgin 0.2 hours for
about 120 million, while Swati has 307 hours for 4.7 million speakers: under
one hour per million speakers in the first case, 65 in the last. The
well-resourced languages owe their position to a single project. Nearly all
the hours of Kinyarwanda come from Common Voice, and nearly all those of Igbo
from NaijaVoices.
 
\emph{(c) The amount needed is known.} Across the languages of Whisper, word
error rate halves for every sixteen-fold increase in training data. Fine-tuning
Whisper large-v3 on Kinyarwanda gives 12.51\% WER with 50 hours, 9.82\% with
200 hours and 7.14\% with about 1,400 hours, and the authors place viable
performance between 50 and 200 hours \citep{akera2025howmuch}. A benchmark on
13 African languages shows the same shape: XLS-R on Swahili goes from 58.23\%
WER with one hour to 26.36\% with 50 hours and 11.36\% with 400 hours
\citep{nahabwe2025benchmarking}.
 
\emph{(d) Fongbe.} The survey counts 7.2 hours for Fongbe, which is the ALFFA
corpus. With the 36 transcribed hours of FFSTC~2, the total is about 44
hours. Fongbe thus sits below the 50-hour
mark, on the steepest part of these curves. With this volume a language
supports neither robust acoustic modeling nor a test set large enough to
compare systems, and conclusions drawn on the few well-resourced African
languages are extended to it without evidence.
 
\paragraph{B2. Narrow domains and narrow speaker bases.} Most of the available
hours are read aloud, from a narrow range of texts, by few or unbalanced
speakers, and systems trained on them do not carry over to other conditions.
 
\emph{(a) Read speech dominates.} The three corpora that supply 92\% of the
transcribed hours are read speech, and so is the main benchmark, FLEURS. The
authors of MMS write that their Bible recordings are almost always single
speaker, that speakers are often male, and that such data may lead to poor
performance on other domains or on unseen speakers. The authors of
AfriSpeech-200 warn that, since all their samples are read from prompts,
models may underperform on spontaneous speech.
 
\emph{(b) Speaker bases are thin or skewed.} An audit of Common Voice~17,
FLEURS and VoxPopuli found that Zulu and Northern Sotho each come from one
speaker in Common Voice \citep{lau2025quality}. In Kallaama, women produce
17.3\% of the speech overall and 10.2\% of the Wolof. Bases of several
thousand speakers, as in NaijaVoices and AfriSpeech-200, are recent
exceptions.
 
\emph{(c) The effect is large, and it has been measured.}
Table~\ref{tab:mismatch} reports the same system on two test sets of the same
language. MMS obtains 43.57\% WER on read Wolof and 101.14\% on the
spontaneous Wolof of Kallaama, and fine-tuning does not close the gap. On
Xhosa and Zulu, error doubles between broadband read speech and telephone
speech. These gaps combine speech style, channel, segmentation and
transcription conventions, and a benchmark built on one corpus controls none
of them. The pattern is not specific to Africa: the Whisper study reports that
models trained on LibriSpeech make about twice as many errors as humans on
other English datasets. Text mismatch has the same effect: in the benchmark
cited under B1, language-model decoding raises WER on Bemba from 49.63\% to
60.72\%.
 
\begin{table}[t]
\centering
\small
\begin{tabularx}{\textwidth}{@{}l Y Y r Y r@{}}
\toprule
Language & System & Test set A & WER & Test set B & WER \\
\midrule
Wolof & MMS & ALFFA, read & 43.57 & Kallaama, spontaneous & 101.14 \\
Wolof & Simba-M (fine-tuned) & ALFFA, read & 34.75 & Kallaama, spontaneous & 100.44 \\
Xhosa & MMS & NCHLT, read & 35.24 & Lwazi, telephone & 73.89 \\
Zulu & MMS & NCHLT, read & 31.31 & Lwazi, telephone & 70.12 \\
Afrikaans & MMS & Common Voice, read & 26.29 & Lwazi, telephone & 92.06 \\
\bottomrule
\end{tabularx}
\caption{Word error rate (\%) of the same system on two test sets of the same
language. Values are those reported by \citet{elmadany2025voice}.}
\label{tab:mismatch}
\end{table}
 
\emph{(d) Fongbe.} Every Fongbe corpus described in the literature is read or
prompted from text, and speaker bases are small: 28 speakers in ALFFA, 8 of
them women, and 20 participants aged 20 to 40 for the recordings added by
FFSTC. FFSTC~2 does not report its number of speakers; each read at least
2,000 sentences translated from French Common Voice text, and speakers whose
accent showed Mahi or Gungbe influence were excluded. One study indicates the
consequence. A model that reaches 9.48\% WER on the read ALFFA test set was
applied to Fongbe videos found online, and native speakers rated its
transcriptions at 36.5 out of 100 on average \citep{adjovi2026speech}. That
evaluation covers 50 segments and should be read as an indication, not as a
measurement.
 
\paragraph{B3. Transcription is the limiting step.} Collecting audio has
become relatively easy. Turning it into reliable text has not.
 
\emph{(a) Audio outpaces transcription.} WAXAL released transcripts for 10\%
of the audio its partners collected. Zambezi Voice has nearly seven
untranscribed hours for each transcribed one, and the West African Radio
Corpus has no transcripts at all. Kunkado started from about 300 hours of
radio; a quarter of the 161 hours it released was corrected by humans, and
the rest carries machine transcripts. In the survey, 1,960 hours in 32
languages are audio only.
 
\emph{(b) The cost per hour is high.} In Kunkado, seven annotators spent about
1,260 hours correcting 39.3 hours of speech, 32 hours of work per hour of
audio, although they started from an automatic transcript. In Kallaama, three
students of linguistics needed nine months to transcribe the corpus. For newly
documented languages, up to 50 hours of work per hour of audio are reported
\citep{liang2025bottleneck}.
 
\emph{(c) The obstacle is the written language.} The authors of Kallaama
report that the official spelling rules are rarely used by the population,
that keyboards lacked some of the required characters, and that transcribers
sometimes could not understand the dialect of a recording, which forced a
second collection campaign. The annotators of Kunkado were not held to a
single Bambara orthography. Writers who follow a fixed convention are few, so
annotators must be trained and checked, and code-switching with French,
English or Arabic adds decisions that guidelines must settle. Writing tone is
the hardest part (B4).
 
\emph{(d) The workarounds move the problem elsewhere.} Prompted reading, where
the text exists before the audio, avoids transcription at the price of the
narrowness described under B2. Machine pre-annotation speeds the work: on
Indian languages, post-editing took 1.2 minutes per utterance against 2.4 for
transcription from scratch \citep{bhogale2026oiwer}. It did not prevent the
32-to-1 ratio above. Automatic labels left unreviewed carry model errors into
the data: in the Kikuyu part of the data-scaling study cited under B1, noisy
or unclear references account for 38.6\% of the utterances with high error.
 
\emph{(e) Fongbe.} Among the corpora of Table~\ref{tab:resources}, none
contains spontaneous Fongbe speech transcribed by hand. In ALFFA and in FFSTC~2 the Fongbe text existed before the
recording; in FFSTC~2 it was drafted by machine translation from French and
revised by linguists. FFSTC pairs Fongbe speech with French text only. The
spontaneous speech that matters most for applications is therefore the least
transcribed, and participatory approaches that involve speaker communities
have become the norm for building resources \citep{nekoto2020participatory}.
 
\paragraph{B4. Tone is under-specified in transcripts, models and metrics.}
Tone carries meaning in most African languages, and it is the layer that
writing, corpora, models and metrics handle worst.
 
\emph{(a) Tone is the rule in African languages and optional in their
writing.} In the sample of the World Atlas of Language Structures, 220 of 527
languages are tonal and virtually all the languages of Africa are; of 68
Niger-Congo languages sampled, five are not \citep{maddieson2013tone}.
Orthographies differ in how much of it they write, from no marking to
exhaustive marking, with reduced systems in between
\citep{bird1999strategies}. Practice departs further from the norm. In
diacritized Yoruba text, 85\% of words carry diacritics, and yet, with very
few exceptions, diacritics are omitted from electronic texts
\citep{orife2018attentive}.
 
\emph{(b) Writing tone is hard, even for trained writers.} In an experiment on
Dschang, a Grassfields language of Cameroon, nearly all participants had
attended tone-marking classes. Tone marks degraded their reading fluency.
Asked to add tone marks to unmarked text, experienced writers reached 83.5\%
accuracy and inexperienced writers 53\%, which the author describes as not
much better than chance \citep{bird1999fluency}. The transcripts of a speech
corpus are produced by writers of this kind.
 
\emph{(c) What is lost without tone can be measured.} In the Yoruba study
above, 32\% of word types written without diacritics correspond to two or more
diacritized forms, and 64\% of monosyllabic types do; a word without
diacritics has 1.47 diacritized alternatives on average, against 1.04 for
French. For Fongbe, removing tone marks from the ALFFA text reduces the
vocabulary from 10,130 to 8,244 words, the out-of-vocabulary rate from 9.1\%
to 4.96\% and the perplexity of the language model from 591 to 138. Tone-free
text is easier to model because it merges distinct words. The loss shows
downstream: in FFSTC~2, translating manual Fongbe transcripts into French
gives 58.9 BLEU with diacritics and 47.39 without, and the authors conclude
that diacritics matter more for translating Fongbe than for recognizing it.
 
\emph{(d) Corpora rarely say what they did.} WAXAL states that transcriptions
use the local script and gives no guideline on tone marks. NaijaVoices settled
discrepancies in diacritics case by case. Kunkado removes diacritics before
training. The builders of the Yoruba corpus ÌròyìnSpeech found diacritics
missing in the news text they crawled and verified them word by word
\citep{ogunremi2024iroyin}. FFSTC does not discuss tone marking. Transcripts
may therefore carry full, partial or no tone marking, and the choice is seldom
documented.
 
\emph{(e) Models and metrics hide the problem.} Self-supervised encoders
encode lexical tone, even when trained on non-tonal languages, and fine-tuning
for recognition weakens that information in models pre-trained on non-tonal
languages \citep{shen2024tone}. Whether fine-tuning on targets that drop or
scramble tone has the same effect has not, to our knowledge, been tested on an
African language. On Yoruba and Uneme, tones remain the hardest features for
current models, and a WER of 0.788 on Yoruba corresponds to a phonological
feature error rate of 0.151 \citep{chen2026linguistically}. Standard metrics
do not expose this: WER counts a wrong tone as a wrong word, CER counts it as
one character among many, and confidence scores do not flag it.
 
\paragraph{B5. Evaluation and documentation are weak.} The results reported
for African languages rest on test sets and reference transcripts that are
rarely examined. We read the papers describing nine corpora, three of them for
Fongbe, and recorded how each handles its test set, its partition and its
references (Table~\ref{tab:practices}). Several of the Fongbe resources were
built by one or more authors of the present paper, and the criticism applies
to them without exception.
 
\emph{(a) Test sets are small.} FLEURS sets aside 350 sentences per language;
its 20 Sub-Saharan languages share 58 hours of test audio, under three hours
each. For Fongbe, the ALFFA test set comes from 4 speakers and the ASR test
set of FFSTC~2 holds under four hours. AfriSpeech-200 shows that a different
scale is feasible, with 750 test speakers.
 
\emph{(b) Partitions are not controlled, and results depend on them.} Common
Voice and AfriSpeech-200 guarantee that a speaker appears in a single split.
This is not the rule. ALFFA Fongbe offers two partitions, and neither is
disjoint on both axes: the category partition takes its test data from 4
speakers and its training data from 25, out of 28, and the speaker partition
reuses nearly all phrases on both sides, with 1,421 phrases in training and
1,410 in test. In FFSTC, several participants could record under the same
credentials. In FFSTC~2, duplicate transcripts were removed from validation
and test only. The effect of such choices is measurable: on Fongbe, holding
out one speaker at a time spreads word error rates over 54.74 points, with a
standard deviation of 12.99, against 1.05 across random splits
\citep{liu2023partition}. This uncertainty is almost never reported.
 
\emph{(c) References are checked once, and agreement is not measured.} WAXAL
and Kallaama used a single transcriber per recording, and the other corpora
rely on one round of votes or validation. None of the nine papers reports an
agreement statistic between transcribers or validators. The cost of this
omission has been measured elsewhere. In the Indian-language study cited under
B3, two human references for the same audio differ by 20.4\% WER on average.
For English, scoring one system against several references instead of one
lowers its WER from 11.21\% to 5.45\% \citep{mcnamara2024style}. A reported
WER thus mixes recognition errors with disagreement among humans, in a
proportion that the reader cannot estimate.
 
\emph{(d) The written norm is left implicit.} The audit cited under B2 found
that the Cantonese portion of FLEURS is 89.8\% Standard Written Chinese and
that its Egyptian Arabic portion is 98.6\% Modern Standard Arabic. The Yoruba
transcripts of FLEURS do not follow standard Yoruba orthography
\citep{alabi2024afrihubert}. A benchmark then measures conformity to a norm
that the corpus never states.
 
\emph{(e) Tone consistency is never quantified.} This is the weakness that
matters most for the present work. Removing tone marks lowered the WER of the
2016 Fongbe system by 29 points, to 14.83\%. In FFSTC~2 the figures are
21.98\% with tone marks and 17.02\% without, a comparison its authors caution
is not direct. For Yoruba, Whisper-small reaches 65.70\% WER on tone-marked
transcripts and 37.90\% on the same transcripts without tone marks
\citep{olusanya2026tone}. None of these studies measures how consistently the
reference tone marks were written. Where agreement on tonal labels has been
measured, it is imperfect even with trained transcribers and a mature
convention: 81\% pairwise agreement on the exact label for English intonation
under ToBI \citep{pitrelli1994tobi}. The gap between tonal and tone-free WER
therefore confounds the errors of the model with the inconsistency of the
references.
 
\emph{(f) Access and basic figures.} The FFSTC papers state no licence, and
the IWSLT 2025 release was restricted to the shared task, with test data in a
private repository \citep{iwslt2025lowres}. Basic figures also differ between
sources: FFSTC~2 is 61 hours in its paper and nearly 57 on the shared task
page, and ALFFA Fongbe is around 10 hours in its paper against the 7.2 counted
by the survey.
 
Sections~\ref{sec:audit} and~\ref{sec:splits} respond to these points for the
present corpus and state where the response is still incomplete.
 
\begin{table}[t]
\centering
\footnotesize
\begin{tabularx}{\textwidth}{@{}>{\raggedright\arraybackslash}p{0.14\textwidth} Y >{\raggedright\arraybackslash}p{0.14\textwidth} Y l l@{}}
\toprule
Corpus & Test set & Speakers disjoint & Check of references & Agreement & Tone \\
\midrule
ALFFA Fongbe & 2,168 segments, 4 speakers & no (category partition) & read prompts & n.r. & n.r. \\
FFSTC & 4 h, 2,482 sentences & n.s. & votes; 0--5 score & n.r. & n.r. \\
FFSTC~2, ASR & 3.93 h, 2.5k sentences & n.s. & one pass by a pair of validators & n.r. & n.r. \\
\midrule
FLEURS & 350 sentences per language & yes (test) & crowd validation & n.r. & n.r. \\
Common Voice & varies by language & yes & two up-votes & n.r. & n.r. \\
AfriSpeech-200 & 18.77 h, 750 speakers & yes & up and down votes & n.r. & n.a. \\
NaijaVoices & 3.34 h, 20 speakers & yes (test) & review of a random subset & n.r. & n.r. \\
WAXAL & not described & not described & one annotator, then quality control & n.r. & n.r. \\
Kallaama & none defined & -- & one transcriber; partial expert review & n.r. & n.a. \\
\bottomrule
\end{tabularx}
\caption{Evaluation and documentation practices as described in each corpus
paper. Agreement: a statistic of agreement between transcribers or validators.
Tone: a measure of the consistency of tone marking. n.r.: not reported; n.s.:
not stated; n.a.: not applicable, tone is not written.}
\label{tab:practices}
\end{table}
 
\subsection{Models, tone and unreliable labels}
\label{sec:models}
 
\paragraph{Multilingual pre-training.} Multilingual pre-training reduces the
amount of transcribed speech a language needs. XLS-R was pre-trained on
436,000 hours in 128 languages \citep{babu2022xlsr}, and MMS on 491,000 hours
in more than 1,400 languages. mHuBERT-147 showed that a compact HuBERT model
trained on 90,000 hours in 147 languages, 16 of them African, can match much
larger encoders \citep{boito2024mhubert,hsu2021hubert}. Two efforts target
Africa: a HuBERT model pre-trained on about 60,000 hours from 21 Sub-Saharan
languages \citep{caubriere2024africa}, and AfriHuBERT, which continued the
pre-training of mHuBERT-147 on more than 10,000 hours covering 1,226 African
languages, many of them with less than ten hours. Supervised multilingual
recognizers such as Whisper, SeamlessM4T \citep{seamless2023} and Omnilingual
ASR \citep{omnilingual2025} extend coverage further.
 
Pre-training does not remove the need for data in the language. In the survey
discussed under B1, MMS, SeamlessM4T and Whisper average more than 75\% WER
across 56 African test sets, and fine-tuning on five hours per language
brings large gains. For Fongbe, only MMS lists the language as supported. On
the ALFFA test set, the three models exceed 85\% WER without Fongbe
fine-tuning, and the best multilingually fine-tuned model reaches 33\%.
Coverage in pre-training prevents complete failure; accuracy is decided by
in-language data and by its match to the target domain. Continued pre-training
on untranscribed speech of the target language is the natural use of audio
that cannot be transcribed (B3), provided reliable transcripts exist to
fine-tune and to evaluate.
 
\paragraph{Modeling tone.} Research on tone in speech recognition has
developed mostly for Mandarin, Cantonese and Vietnamese, where large
tone-labelled corpora exist. Classical systems added pitch features to the
acoustic front end and used tone-dependent phones
\citep{ghahremani2014pitch}. End-to-end work treats tone as a sequence
prediction problem that a network learns from the signal, for example with CTC
\citep{lugosch2018tone}. Recent work acts at three levels. In the encoder,
SITA adapts wav2vec-style models so that representations become invariant to
the speaker while keeping lexical tones apart, on Hmong and Mandarin
\citep{xu2026sita}. In the output layer, Latent Softmax models tone-marked
vowels as subclasses of their base vowels inside a CTC-compatible layer, so
that tonal and non-tonal supervision can be mixed \citep{jiang2026latent}.
After recognition, CantoASR pairs a Whisper model adapted for tone
discrimination with an audio language model that uses prosodic cues to correct
the transcript \citep{chen2025cantoasr}. For African languages the dominant
approach is restoration from text: the Yoruba study cited under B4 restores
diacritics with 95.4\% accuracy using a sequence-to-sequence model, and Yoruba
speech corpora have been built with diacritized transcripts
\citep{gutkin2020yoruba}.
 
\paragraph{Learning from unreliable labels.} A corpus with a reliable tier and
a noisier one calls for methods that tolerate label errors. Semi-supervised
training with pseudo-labels, as in noisy student training, uses a model
trained on trusted data to label the rest \citep{park2020noisy}. Other methods
change the training criterion. Star Temporal Classification extends CTC to
transcripts with missing tokens and recovers most of the supervised
performance when up to 70\% of the labels are missing \citep{pratap2022stc}.
Omni-temporal Classification handles substitutions and insertions as well and
remains stable with transcripts containing up to 70\% errors
\citep{gao2023otc}. These results were obtained on English with simulated
noise. Whether they hold for real annotation noise concentrated on tone marks
is an open question that requires a corpus where such noise is present and
measured.
 
\paragraph{Open questions.} Three questions follow, and none can be answered
without a large tone-marked corpus. Should tone be predicted jointly with
segments, by a separate head, or restored afterwards from text? How much of
the tone in a transcript is predictable from text alone, and how much needs
the audio? And how should systems be compared when the reference tone marks
are themselves inconsistent (B5)?
 
\subsection{Positioning}
\label{sec:positioning}
 
Table~\ref{tab:positioning} states how the present corpus addresses each
bottleneck, and where it does not.
 
\begin{table}[t]
\centering
\small
\begin{tabularx}{\textwidth}{@{}>{\raggedright\arraybackslash}p{0.27\textwidth} Y Y@{}}
\toprule
Bottleneck & Contribution of this work & What remains open \\
\midrule
B1. Scarce transcribed speech & About 690 h of Fongbe speech, about 350 h transcribed; an order of magnitude above prior public resources & One language; hours per tier still provisional \\
B2. Narrow domains and speakers & Guided spontaneous speech from more than 2500 speakers, with speaker identifiers & No telephone or conversational speech; coverage by region to be reported \\
B3. Transcription as limiting step & Trained annotators on a dedicated platform; a lower-reliability tier kept and labelled instead of discarded & About half of the audio is untranscribed \\
B4. Tone under-specified & Tone-marked transcripts, a written convention, tone-aware metrics, three tonal modeling baselines & Convention still being harmonised \\
B5. Weak evaluation and documentation & Audit of tonal consistency; speaker-disjoint, deduplicated splits; harmonised test set; datasheet & Inter-annotator agreement not yet measured \\
\bottomrule
\end{tabularx}
\caption{Bottlenecks identified in Section~\ref{sec:bottlenecks} and how this
work addresses them.}
\label{tab:positioning}
\end{table}
\section{Data Collection Methodology}
\label{sec:creation}

A corpus is a set of decisions made before anyone presses record. We made
four, and everything below follows from them.

\subsection{Design goals}

\begin{itemize}
  \item \textbf{Scale in the language itself.} Enough untranscribed speech to
    adapt a self-supervised encoder to Fongbe acoustics. Pre-training on other
    languages does not replace it.
  \item \textbf{Tone in the transcripts.} Transcriptions that write tone. A
    model cannot learn what the labels do not contain.
  \item \textbf{Speaker identity.} A stable identifier for every recording
    session, so that splits can be disjoint on it. Without it, test scores
    measure memorised voices.
  \item \textbf{Speech people produce.} Speech that speakers formulate
    themselves, not text they read aloud. Users do not read sentences to a
    voice service. They talk to it.
\end{itemize}

None of the four is new. Each answers a failure of earlier practice that
Section~\ref{sec:bottlenecks} documents: thin data (B1), read speech (B2),
single-pass transcription (B3), tone left unspecified (B4), and partitions that
leak speakers (B5). The subsections below say what earlier corpora did, where
that breaks, and why we did otherwise.

\subsection{Project, roles and workflow}
\label{sec:workflow}

The data come from the \emph{J'aime Ma Langue} project, which collects voice
data in Fon (Fongbe). It is run by the Institute for Inclusive Digital Africa
(IIDiA) with the Beninese Agency for Information Systems and Digital Affairs
(ASIN). We organised the work as a pipeline of five roles
(Table~\ref{tab:roles}), each with a written working guide. The principle is
simple: no item enters the validated data until a person has listened to the
audio and a second person has checked the text against it. A linguistic
supervisor (\emph{encadreur linguistique}) settles disputes and answers
questions on the language.

\begin{table}[t]
\centering
\small
\begin{tabularx}{\textwidth}{@{}l r Y Y@{}}
\toprule
Role & People & Task & Decision \\
\midrule
Contributor (collector) & 2,420 & Records a spoken response to a prompt & Submits the recording \\
Audio validator & 45 & Listens to each recording from start to end & Accepts or rejects the audio; logs anomalies in a register \\
Transcriber & 31 & Writes what is said, with tone marks & Submits the transcription \\
Transcription validator & 11 & Checks the text against the audio, line by line & Corrects minor errors and validates, or rejects \\
Linguistic supervisor & 1 & Answers language questions and reviews disputed items & Final accept or reject \\
\bottomrule
\end{tabularx}
\caption{Roles in the collection and annotation pipeline, as defined in the
working guides, with the number of people who held each role.}
\label{tab:roles}
\end{table}

Annotators (validators and transcribers) were recruited through an open call on
social networks, and trained in five one-hour sessions on the rules for writing
Fongbe. They were paid according to objectives, in hours of audio processed.

A caveat that matters. The guides say what people were told to do. They do not
say what people did. How closely the transcripts follow the rules is an
empirical question, and Section~\ref{sec:audit} answers it.

\subsection{Collection platform and participants}

All recordings of the project were collected through a web platform operated by
the project team, where contributors register, possibly with a telephone number,
and record on their own phone, tablet or computer. Audio is captured at 48~kHz as
mono Opus in a WebM container, and is converted to 16~kHz mono FLAC for
release.

Contributors are people who can express themselves in Fon; that was the
selection criterion, and it is declared, not tested. In all, more than 2,500 contributors registered. They
come from the twelve departments of Benin (Atlantique, Littoral, Collines,
Borgou, Ouémé, Alibori, Zou, Atacora, Donga, Mono, Plateau and Couffo), with
registrations from towns such as Abomey, Ouidah, Cotonou, Parakou, Kandi,
Malanville, Djougou, Kouandé and Glazoué. We do not claim a dialect-balanced
sample: no dialect label was collected. Each speaker gave informed consent
before recording (see Section~\ref{sec:ethics}).

Roles were kept apart, with small exceptions that we report. Over the
318,432 recordings, one contributor transcribed their own recording, none
validated their own audio or transcription, and ten transcriptions were
validated by the person who wrote them. Thirteen people held both the
contributor and transcriber roles, and five both the contributor and
transcription-validator roles, on different recordings.

\subsection{Elicitation}
\label{sec:elicitation}

Contributors answered prompts shown on screen, and each prompt is an image.
There are 3{,}823 distinct images of three kinds
(Table~\ref{tab:prompts}). About half of the recordings answer a photograph of
everyday life or of a theme (hotels, market, banks, children, supermarket,
house, cars, money, mobile money), which the contributor describes in their own
words. The other half answer a written French sentence, shown as an image, which
the contributor says in Fongbe. The platform asks for a response of 5 to 15
seconds.

\begin{table}[t]
\centering
\small
\begin{tabularx}{\textwidth}{@{}Y r r r@{}}
\toprule
Prompt & Distinct images & Recordings & Share \\
\midrule
Written French sentence, to say in Fongbe & 2,126 & 159,312 & 50.0\% \\
Photograph of everyday life & 1,123 & 157,601 & 49.5\% \\
Thematic photograph & 574 & 1,519 & 0.5\% \\
\midrule
Total & 3,823 & 318,432 & 100\% \\
\bottomrule
\end{tabularx}
\caption{Prompts used to elicit speech on the platform.}
\label{tab:prompts}
\end{table}

The audio validators' guide defines what a usable response looks like. For a
description, a contributor must:

\begin{itemize}
  \item speak naturally and continuously, and not read a text aloud;
  \item avoid fillers such as \emph{euh} and \emph{hmm};
  \item avoid repeating a word twice in a row, which mostly means stuttering,
    and avoid repeating the same idea;
  \item avoid phrases that point at the picture, such as ``this image shows''
    or ``I see'', and describe the content directly;
  \item be as descriptive or creative as possible.
\end{itemize}

\paragraph{Why images, and not Fongbe text.} The usual way to get a transcript
is to write the text first and have people read it. That is how NCHLT, Common
Voice, ALFFA and FFSTC~2 were built (Section~\ref{sec:resources}). For Fongbe it
has a specific flaw. The text must exist first. In FFSTC~2 it was drafted by
machine translation from French, and the speakers must then read a language many
of them rarely read. Reading also gives read prosody, and read speech is not
what a voice service hears (B2). An image asks for no written Fongbe at all.
The idea has a long history in speech and vision research, where spoken
captions of Flickr images were collected by asking crowd workers to describe
them \citep{harwath2015deep}, and WAXAL applies it to African languages
\citep{diack2026waxal}. What we add is the pairing of such prompts with human
transcription written with tone marks in Fongbe, and a second, cheaper prompt,
a French sentence to say in Fongbe. That second prompt fixes the content, but
not the Fongbe words, so speakers still choose their own phrasing. It may also
bring French constructions into the Fongbe, a possibility we have not tested.
To our knowledge no earlier Fongbe corpus combines these ingredients; the public
Zenodo set is read speech by 13 participants.

The result is natural phrasing and a broad vocabulary. It also has two costs,
and we state them plainly. First, many speakers answer the same prompts, so
utterances can share a structure and differ in a few words. This inflates test
scores unless the splits account for it (Section~\ref{sec:splits}). Overlap
between training and test data makes a model look as if it generalises when it
memorises, and it has been found in several public NLP benchmarks
\citep{elangovan2021memorization}. Speech corpora built from a fixed set of
prompts are exposed to the same risk. Second, disfluent speech was rejected by
design. The corpus is therefore closer to fluent, planned speech than to
conversation (Section~\ref{sec:limitations}). Models do worse on disfluent
speech, and stuttered speech shows it most clearly \citep{mujtaba2024lost}.
Even on English conversational speech, a recognizer at human-level error still
confuses a filled pause with a backchannel, a mistake humans rarely make
\citep{stolcke2017comparing}. Our corpus will not teach that. We chose this
trade-off knowingly. It buys clean supervision and gives up some realism.

\subsection{Audio validation}
\label{sec:audioval}

\paragraph{Why named validators, and not votes.} The reference design for
crowdsourced speech is Common Voice, in which anonymous volunteers vote on each
clip \citep{ardila2020common}. It scales to thousands of hours. Its validation
rests on votes, and a vote carries a verdict, not a reason, so one cannot easily
ask why a clip was rejected or whether validators drifted. We chose a smaller
design: named validators with a written guide, a register in which every anomaly
is logged with its cause, and a supervisor who settles disputes. It scales less,
and it yields data about the filtering itself.

The platform first rejects some recordings automatically, for a level that is
too loud or too quiet, a silence of three seconds or more, or a processing
error. Validators then listened to the remaining recordings in full, preferably
with headphones. They did not edit or trim the audio. Their job was to judge it,
not to repair it. A recording is accepted when it is clear, mostly in Fon and
usable without correction; the guide's example is a clear recording that is 95\%
Fon. It is rejected when one of the following holds.

\begin{itemize}
  \item \textbf{Language}: the dominant language is not Fon. Code-switching,
    loanwords and other languages (French, Goun, Yoruba and others) are
    tolerated when coherent with the context, and are noted.
  \item \textbf{Signal}: cuts, echo, unacceptable volume, strong background
    noise, background music, or several indistinct voices. Minor irregularities
    such as breath or distant noise are logged, and the recording is kept if it
    stays usable.
  \item \textbf{Delivery}: recited, repeated or too hesitant speech; a volume
    that is not constant; or pronunciation that is not representative of
    current spoken Fon.
  \item \textbf{Content}: a response unrelated to the image, a description that
    breaks a rule of Section~\ref{sec:elicitation}, or an inaudible segment.
\end{itemize}

Validators also logged atypical items, such as a loanword, an unusual tone or a
rare expression, and reported recurring problems to the supervisor. The outcome
is reported in Section~\ref{sec:validation}.

\subsection{Transcription and tonal annotation}
\label{sec:annotation}

\paragraph{Why two passes.} Among the corpora we reviewed in
Table~\ref{tab:practices}, the common practice is one pass: a single
transcriber, or one round of votes. Nobody then knows how often the first person
is wrong. We put two people on every validated item: a transcriber, then a
validator who checks the text against the audio. The platform's history
confirms that validators edit the transcriber's text: each of the 91,155
modifications keeps the previous text and the new one. The validator reads the
transcriber's text, so this is a check, not an independent transcription, and it
does not yield an agreement statistic (Section~\ref{sec:audit}).

Transcribers listened to each recording and typed what they heard in the
national orthography, with tone marks. They were advised to use a keyboard with
the Fongbe alphabet and diacritics. The rules were short: write what is said, do
not interpret or rephrase, check before submitting, and skip an item when in
doubt. The transcribers' guide also asks for a French translation of each
sentence, but the exported data contain none (Section~\ref{sec:limitations}).

Transcription validators then read each line against the audio. They corrected
minor errors in place (diacritics, typography, spelling consistency) and
rejected a transcription with larger errors. The guide offers a rule of thumb:
more than three errors, reject; fewer, correct and validate. A speaker who
cannot be understood is flagged with the zone and the reason, and the item is
invalidated. Recurring decisions go into a file shared by all validators and the
supervisor. Review is not complete: on 13 October 2026, 53.4\% of the
transcriptions produced had been reviewed, and only reviewed ones are validated
(Section~\ref{sec:validation}).

\paragraph{Validated and unreviewed transcriptions.} We keep two states apart
throughout. A transcription is \emph{validated} when a transcriber wrote it and a
second person checked it. It is \emph{unreviewed} when no second person has
checked it yet, and its reliability is lower or unverified.

Between the manifests of July 2026 and the frozen export of 1 October 2026,
transcription validators corrected the text of many utterances in the
platform. We call this the correction pass, and Section~\ref{sec:audit}
reports its effect.

\subsection{Orthographic and tonal conventions}
\label{sec:conventions}

Transcriptions follow the Beninese national alphabet: the Latin script extended
with ɖ, ɛ and ɔ, and digraphs for single consonants, including \emph{gb},
\emph{kp}, \emph{ny}, \emph{hw} and \emph{xw}. Nasal vowels are written with a
following \emph{n}.

Fongbe has two underlying tones, high and low, with rising, falling and mid
realizations on the surface \citep{lefebvre2002grammar}. Tone is written with
diacritics on the vowel. Table~\ref{tab:marks} counts the marks in the validated
data. Acute and caron account for 98\% of them. The grave is rare, which
suggests that low tone is mostly left unmarked, and more than half of all
vowels carry no mark.
\begin{table}[t]
\centering
\small
\begin{tabular}{@{}l r r@{}}
\toprule
Mark & Vowels & Share of marks \\
\midrule
Acute & 568,986 & 78.7\% \\
Caron & 139,239 & 19.3\% \\
Grave & 14,556 & 2.0\% \\
Circumflex & 189 & $<$0.1\% \\
Macron & 3 & $<$0.1\% \\
\midrule
All marks & 722,973 & 100\% \\
No mark & 819,885 & --- \\
All vowels & 1,542,858 & --- \\
\bottomrule
\end{tabular}
\caption{Tone marks on vowels in the validated data (1,085,290 words).}
\label{tab:marks}
\end{table}

The transcribers' guide asks for tone marks because they carry meaning: leaving
them out can change the meaning of a word. But it stresses high and modulated
tones, and says nothing about how completely every vowel must be marked, nor
what an unmarked vowel means. That gap is a plausible source of the differences
in tone-mark density between annotators that we measure in
Section~\ref{sec:audit}. The audit alone cannot prove it. No single written
convention existed during annotation, and the guides are the only written
rules. A convention note, validated by linguists, is planned and will be
released with the data.

Word boundaries are a second source of variation, and the audit found examples
such as \emph{nyɔnu} `woman' against \emph{nyɔ nu} `to be good for`, and
\emph{mimɔ} `the act of seeing` against \emph{mi mɔ} `you see`.

The guides add four rules that bear on recognition. The fourth, no
interpretation, answers a specific failure. The audit cited under B2 found that
the Cantonese portion of FLEURS is almost entirely Standard Written Chinese, and
its Egyptian Arabic portion Modern Standard Arabic. The transcripts followed the
written norm, not the speech. A benchmark built that way scores conformity to
the norm.

\begin{itemize}
  \item \textbf{Full word forms.} Unusual or excessive contractions are not
    written. The guide's example is \emph{xwe dó é} instead of a contracted
    \emph{xwe d'é}. Whole forms are easier for a recognizer to learn.
    Contractions that are common in speech remain allowed.
  \item \textbf{One spelling per word.} Where variants exist, the project
    picks a standard form and documents the choice.
  \item \textbf{Foreign words kept.} Code-switched words and loanwords, French
    in particular, are written as said and never translated.
  \item \textbf{No interpretation.} The transcript records what is said, not
    what the speaker meant.
\end{itemize}

\subsection{Text normalization}
\label{sec:normalization}

Two layers of text exist, and users should not confuse them.

\paragraph{Published transcripts.} They keep the text as the annotators wrote
it. French words are in straight double quotation marks, which occur in 16.5\%
of utterances. There is no markup and no separate field. Proper names start with
a capital letter, and about 95\% of utterances begin with a capital and end with
a full stop. The norm asks for numbers in letters, as spoken; digits still occur
in 0.6\% of utterances (336 of 60,953).

\paragraph{Training and scoring text.} The pipeline used so far lowercases the
text, removes punctuation and digits, and keeps tone marks. A tone-free
projection is obtained by removing the marks. The scoring script that we will
release adds four rules, so that scores can be tied to one exact text form.

\begin{enumerate}
  \item \textbf{Unicode form.} Text is stored in NFD, so that a base letter and
    its tone mark are separate code points. NFC is for display only.
  \item \textbf{Atomic digraphs.} \emph{gb}, \emph{kp}, \emph{ny}, \emph{hw}
    and \emph{xw} are single units in tokenization and in character-level
    scoring.
  \item \textbf{Closed inventory.} A linter rejects any character outside the
    Fongbe inventory and a short list of allowed symbols. Rejected items are
    flagged, never corrected silently.
  \item \textbf{Projections.} Tone-free scores always come from the projection
    of the canonical form, never from a separately edited text.
\end{enumerate}

\subsection{Storage and versioning}

Audio and transcripts carry stable utterance and speaker identifiers and are
exported to a standard dataset format with one manifest per split. The data used
in this paper are the split v2.1, built on 1 October 2026 from the export of
the same date, and every manifest has a SHA-256 fingerprint. The split can be
rebuilt byte for byte. The normalization script has no version number yet, and
we count that among the limits of this release.

\section{Dataset Statistics}
\label{sec:description}

\subsection{Size and review status}
\label{sec:tiers}

The project collected about 695 hours of Fongbe speech. On 13 October 2026,
about 351 hours of it had a transcription, and about 344 hours had none. Of the
transcribed hours, 176 were validated by a second person.
Table~\ref{tab:subsets} gives the subsets used in the rest of the paper.

\begin{table}[t]
\centering
\small
\begin{tabularx}{\textwidth}{@{}>{\raggedright\arraybackslash}p{0.27\textwidth} r Y Y@{}}
\toprule
Subset & Hours & Transcription & Main use \\
\midrule
All speech collected & 695 & Partly transcribed & Self-supervised adaptation \\
Transcribed (13 Oct 2026) & 351 & Tone-marked; 53\% reviewed & --- \\
\quad validated by a second person & 176 & Tone-marked, checked & Supervised training, development, test \\
\quad not yet validated & 175 & Unreviewed (about 166 h) or rejected (about 9 h) & Noisy supervision, robustness studies \\
Validated, frozen export (1 Oct 2026) & 159 & Utterances of 2 to 30 s & Source of the split \\
\quad of which in split v2.1 & 131 & After removing text duplicates & Training, development, test \\
Untranscribed & about 344 & None & Self-supervised adaptation, pseudo-labelling \\
\bottomrule
\end{tabularx}
\caption{Subsets of the corpus. Hours are rounded. The totals come from
different dates (695 h from the audio audit of 1 October, the others from the
platform registers of 13 October, except the export), so the untranscribed figure
is an estimate.}
\label{tab:subsets}
\end{table}

Table~\ref{tab:splitstats} gives the exact counts of the frozen split v2.1. Of the 159 validated hours, 131 were kept in the split. The rest was
removed because its text duplicated development or test text (1,189
utterances) or because the speaker fell outside the partition.

\begin{table}[t]
\centering
\small
\begin{tabular}{@{}l r r r r@{}}
\toprule
Subset & Utterances & Hours & Speaker IDs & Words \\
\midrule
Train & 50,323 & 107.28 & 612 & 895,390 \\
Development & 4,248 & 9.58 & 38 & 72,252 \\
Test & 6,382 & 13.97 & 60 & 117,648 \\
\quad of which test-strict & 5,020 & 11.01 & 44 & --- \\
\midrule
Total, split v2.1 & 60,953 & 130.82 & 710 & 1,085,290 \\
\bottomrule
\end{tabular}
\caption{Counts per subset. Words are occurrences after removing punctuation
and digits, tone marks kept. A speaker ID is one recording session
(Section~\ref{sec:speakers}).}
\label{tab:splitstats}
\end{table}

\subsection{Speakers and metadata}
\label{sec:speakers}

Two numbers describe the speakers, and they differ. In all, 2,420 contributors
registered. The manifests of the validated data carry 710 speaker identifiers.
An identifier corresponds to one recording session, so a person who recorded in
several sessions holds several identifiers. Disjointness between splits is
therefore guaranteed at the level of the identifier, not of the person.

Contributions are very uneven. The median identifier holds 1.2 minutes of audio,
the smallest 0.08 minutes and the largest 3.75 hours. In training the median is
0.8 minutes, while development and test identifiers hold more, at 12.5 and 9.9
minutes. Sex and age are not in the manifests of the validated data. The
metadata schema is given in Appendix~\ref{app:schema}.

\subsection{Lexical and tonal content}

The content is what the protocol made it (Section~\ref{sec:elicitation}).
Prompts are images and written French sentences, so the vocabulary is concrete,
and many speakers answer the same prompts. Fillers, stuttering and
picture-pointing phrases were filtered out at validation. Loanwords and
code-switching, mostly French, were kept when coherent with the context: French
words appear in 16.5\% of utterances (16.6\% in training, 17.2\% in
development, 15.9\% in test). The transcripts therefore contain some non-Fongbe
tokens, and that is deliberate: it is how people speak.

Utterances are short (Table~\ref{tab:durations}), as the platform asks for 5 to
15 seconds and the export keeps 2 to 30. The median is 7.1 seconds in the whole
set and 7.4 in the test set.

\begin{table}[t]
\centering
\small
\begin{tabular}{@{}l r r r r r@{}}
\toprule
Subset & Min & Q1 & Median & Q3 & Max \\
\midrule
Train & 2.67 & 6.06 & 7.06 & 8.64 & 27.01 \\
Development & 5.02 & 6.24 & 7.44 & 9.42 & 21.82 \\
Test & 4.31 & 6.15 & 7.38 & 9.10 & 16.60 \\
All & 2.67 & 6.09 & 7.10 & 8.75 & 27.01 \\
\bottomrule
\end{tabular}
\caption{Utterance duration in seconds (mean: 7.73).}
\label{tab:durations}
\end{table}

The vocabulary has 13,778 distinct word forms with tone marks and 10,223
without, which is 1.35 times more forms when tone is written. In training alone
the figures are 12,325 and 9,187.  Table~\ref{tab:marks} gives the
distribution of tone marks.

Repetition is limited but not absent. In the validated data, 549 texts occur more than once,
which is 1,245 utterances (2.04\%), and 216 of these texts are said by different
speakers. Within the same speaker, 377 groups of identical utterances leave 439
utterances in excess (0.80 hours).

\subsection{Validation outcomes}
\label{sec:validation}

Audio and transcription validators logged accept and reject decisions with
reasons (Sections~\ref{sec:audioval} and~\ref{sec:annotation}). The registers,
as of 13 October 2026, give the following.

\paragraph{Audio.} Of 316,793 recordings processed (693.80 hours), 272,370 were
accepted (590.21 hours), which is 86.0\% of recordings and 85.1\% of hours, and
44,423 were rejected (103.60 hours), which is 14.0\%. Two thirds of the
rejections are automatic: 30,213 recordings (71.79 hours, 68\% of rejections)
for a level that is too loud or too quiet, a silence of three seconds or more,
or a processing error. Validators rejected 14,210 recordings (31.81 hours). They
ticked one or several reasons: background noise or interference, poor audio
quality, a problem of language or pronunciation, content unrelated to the image,
a technical problem such as distortion or clipping, a level too low or too high,
or a free-text reason.

\paragraph{Transcription.} Annotators produced 163,974 transcriptions (351.11
hours). Of these, 87,629 (53.4\%) had been reviewed: 84,062 were validated
(176.44 hours) and 3,567 were rejected (8.72 hours), which is 4.1\% of the
reviewed transcriptions. The remaining 46.6\% are not yet reviewed and are not
validated.

\subsection{Annotation quality audit}
\label{sec:audit}

Tone is the least consistent dimension of the transcriptions. We measured by how
much, twice: on the first split we built (v1.0), before review, and on the
validated data (v2.1). The audit ran automatic checks over the transcribed data:
Unicode and inventory linting, tonal variants per word form, tone-mark density
per annotator, speech-rate outliers, language identification of the text, and
near-duplicate detection. Agreement between three recognition systems was also
used to flag suspect transcriptions. The three systems share training data, so
their votes are not independent. We treat them as a filter, not as ground
truth. The same caution applies to self-training with a teacher model, whose
errors reappear in what it labels (Section~\ref{sec:models}).

\begin{table}[t]
\centering
\small
\begin{tabularx}{\textwidth}{@{}Y r r@{}}
\toprule
Finding & Before review (v1.0) & Validated (v2.1) \\
\midrule
Tone-free word forms written with more than one tonal spelling & 25.6\% (4,330 forms) & 22.0\% (2,245 of 10,223) \\
Share of word occurrences carried by these forms & 96.8\% & 94.5\% (1,025,064 of 1,085,290) \\
Tone-mark density across annotators (marks per vowel) & 0.377 to 0.495 (18 annotators) & 0.455 to 0.491 (22 annotators) \\
Gap between WER with and without tone marks, same system (MMS), in points & 11.5 (unreviewed references) & 6.1 \\
Share of that gap due to words that differ only in tone, pilot system & about 89\% & not measured \\
\bottomrule
\end{tabularx}
\caption{Main findings of the annotation quality audit. Density is computed for
annotators with at least 2,000 vowels. The two manifests do not share
annotator identifiers, so the comparison is between distributions, not
between persons.}
\label{tab:audit}
\end{table}

Four observations follow from Table~\ref{tab:audit}.

\paragraph{Tonal variation is concentrated.} A fifth of the word forms appear
with several tonal spellings, and these forms carry almost every occurrence.
They are the frequent words. Reviewing the most frequent forms first therefore
removes most of the variation at limited cost.

\paragraph{Annotators followed different conventions, and review narrowed the
gap.} Before review, tone-mark density differed by 31\% in relative terms
between the sparsest and the densest annotator, and four annotators marked
about 0.38 to 0.39 marks per vowel. After validation the difference is 8\% and
no annotator is below 0.40. The variation was systematic, not random. A model can
then lower its tone error by imitating the majority annotator instead of
listening to the speech. The same thing has been shown in text. In three
language-understanding datasets, a few prolific crowd workers wrote most of the
examples; giving the model the annotator's identity improved its score, and
models often failed on examples from annotators they had not seen
\citep{geva2019annotator}. Nothing suggests speech transcription is immune.
The review is consistent with validators aligning the text, but the two
manifests differ in content, so we do not claim it as the cause.

\paragraph{Tone dominates the tone-sensitive error.} On a pilot system, nearly
nine tenths of the difference between WER with and without tone marks came from
words that are right except for tone. Part of that difference comes from the
references, not the model. On the validated references the same gap is
nearly halved, from 11.5 to 6.1 points, for one system. Validation corrects a
large part of the tonal inconsistency, and does not remove all of it.

\paragraph{Review changes a lot of text.} Between the manifests of July 2026 and
the export of 1 October, transcription validators made 14,558, 21,754 and
25,859 modifications in July, August and September. Among the utterances
that were already in the July manifests, and comparing with their July text
without punctuation or case, 35.2\% changed in training (10,820 of 30,750),
41.0\% in development (1,136 of 2,772) and 38.8\% in test (1,293 of 3,330).
In training, the changes are in letters for 6,549 utterances, in tone alone for
2,453 and in word segmentation alone for 1,818, one category per utterance.
Tone alone is therefore a fifth of the changes and 8\% of the training
utterances. More than a third of the unreviewed text was wrong in some respect,
and any score computed on July references is not comparable with one computed
on the current ones.

Not all tonal variation is noise. Before calling all of this noise, recall that
human label variation is often treated as noise when part of it is signal
\citep{plank2022problem}. Grammatical tone, tonal sandhi and context
legitimately change the tone of a word form. Telling a legitimate variant from
an inconsistency is a linguistic decision, not a statistical one, and the
project's linguists are reviewing it. Treating each annotator's labels as their
own task, instead of collapsing them by majority vote, can match or beat
training on the majority label on subjective tasks \citep{davani2022dealing}.
That is why the release keeps annotator identifiers.

The audit also looked for other classes of problem in the validated data.
Utterances whose speech rate is implausible for their transcript (fewer than
2.6 or more than 12 letters per second) number 387 in training (0.97 hours), 54
in development (0.13 hours) and 71 in test (0.15 hours). We did not measure
transcripts that are not in Fongbe. Near-duplicate sentences across speakers
and repeated sentences within a speaker are counted in
Section~\ref{sec:validation}, and the duplicates of development and test were
removed from training when the split was built. No single convention note
existed, and the review narrowed the gap between annotators without bringing
them to one convention.

We have not yet measured inter-annotator agreement on doubly annotated data.
This is the main gap, and it is a real one. There is no blind double
annotation. The only measure available is the review of July to September,
which is not an independent annotation. Professional human transcribers
of English conversational speech disagree with the reference at 5.9\% on
Switchboard and 11.3\% on CallHome, and a more careful protocol brings those
to 5.1\% and 6.8\% \citep{stolcke2017comparing}. These are words in a language
with a settled orthography. With optional tone marks we have no reason to
expect better. A double annotation of a sample of the test set is planned and
will be reported in the next version of this paper.

\subsection{Consequences for the release}
\label{sec:consequences}

The audit changes how the data should be used, and the release reflects it:

\begin{itemize}
  \item \textbf{Training data are released as they are}, with review-status labels and
    annotator identifiers, so that users can model or filter the noise.
  \item \textbf{The test set needs more work.} Its utterances are validated by a
    second person, like the training ones, but have not been harmonised under a
    single written convention. We plan to have a small group of trained
    annotators re-listen to it, harmonise it and clean it of the classes above.
    The annotators of the current test set are not disjoint from those of the
    training set: 25 of its 28 annotators also transcribed training
    utterances, the other three transcribed one test utterance each, and all 24
    annotators of the development set also transcribed training utterances.
    Keeping test annotators apart from training annotators is what the
    text-based evidence recommends \citep{geva2019annotator}; the planned group
    will be chosen for that. Speakers, as identified in the manifests, are
    disjoint across the three sets.
  \item \textbf{The validated data are described as validated, not as high quality.} Four
    measured facts support its reliability: a second person validated every
    transcription; the gap in tone-mark density between annotators narrowed; no
    development or test text appears in training; and the tone-sensitive gap in
    WER is nearly halved on validated references. Three facts limit the claim:
    there is no written tonal convention, no inter-annotator agreement is
    measured, and annotators are shared across the sets.
  \item \textbf{A list of accepted tonal variants} may accompany the
    evaluation script if linguists confirm that some forms legitimately admit
    several tones.
\end{itemize}

\subsection{Splits and scoring conventions}
\label{sec:splits}

We propose the following protocol for using the data. It follows from the
audit, not from habit.

\paragraph{Splits.} Training, development and test sets are disjoint on the
speaker identifier: no identifier appears in more than one set. As
Section~\ref{sec:speakers} explains, an identifier is a recording session, so
disjointness holds at that level. The test set holds 13.97 hours, 6,382
utterances and 60 identifiers; a stricter subset holds 11.01 hours, 5,020
utterances and 44 identifiers. Many speakers answer the same prompts, so a
random split would let models score well by memorising prompts and phrasings. The
split removes from the training data any sentence identical, or within one word,
to a development or test sentence (1,189 utterances), and keeps a single
occurrence of each sentence per speaker in the test set. Development and test sets come
from the validated data only.

\paragraph{Metrics.}\label{sec:metrics} All metrics are computed on normalized
text (Section~\ref{sec:normalization}) and micro-averaged over the test set,
with macro-averages over speakers alongside to expose speaker imbalance. We
define five.

\begin{itemize}
  \item \textbf{CER}: character error rate, with digraphs and tone marks
    counted as units.
  \item \textbf{WER}: word error rate with tone marks. A word with one wrong
    tone counts as wrong.
  \item \textbf{WER-nt}: word error rate on the tone-free projection of
    reference and hypothesis.
  \item \textbf{TSER}: tonal syllable error rate. Reference and hypothesis are
    segmented into syllables, and a syllable is correct only if both its
    segments and its tone are correct.
  \item \textbf{Conditional TER}: among aligned syllables whose segments are
    correct, the proportion whose tone is wrong.
\end{itemize}

With $S$, $D$ and $I$ the numbers of substituted, deleted and inserted
syllables and $N_{\mathrm{syl}}$ the number of reference syllables:
\begin{align}
  \mathrm{TSER} &= \frac{S + D + I}{N_{\mathrm{syl}}}, \\[4pt]
  \mathrm{TER}_{\mathrm{cond}} &=
  \frac{\#\{\text{syllables with correct segments and wrong tone}\}}
       {\#\{\text{syllables with correct segments}\}} .
\end{align}

WER and CER weigh tone poorly. In WER one tone error invalidates the whole
word, and in CER it weighs a single mark whose cost depends on the Unicode
form. TSER and conditional TER make tone explicit, and each guards against
gaming the other: omitting hard passages to lower TER is penalised by TSER.
The syllabification rules are being validated on the corpus and will be
released with the scoring script.

\section{Limitations and Considerations}
\label{sec:limitations}

A dataset paper should say where its data fail before others find out. This
section lists the limits, then what they imply for anyone who trains or
evaluates on the corpus, then the ethical questions.

\subsection{Limitations}

The main limitation is that we have not measured inter-annotator agreement on
tone on doubly annotated data. The others follow.

\begin{itemize}
  \item \textbf{No recognition results.} This paper describes data. It
    reports no baselines, and quotes error rates only to audit the references.
    Baselines and a benchmark will accompany the release, where the scoring
    script and the frozen manifests can be cited together.
  \item \textbf{Provisional review status.} Only 53\% of the transcriptions
    produced are reviewed, so the validated hours will grow, and the figures of
    this paper will change with them.
  \item \textbf{Approximate figures.} Hours are rounded until the manifests
    are frozen for release.
  \item \textbf{Coverage.} The corpus consists of prompted responses. It
    contains no telephone or conversational speech. No dialect label was
    collected, and sex and age are absent from the manifests, so we
    cannot report its balance across dialects, age groups and sexes.
  \item \textbf{Fluent, guided speech.} Validators rejected hesitant,
    recited, repeated and filler-laden recordings by design, so the corpus
    under-represents disfluent and conversational speech. Models trained on it
    may degrade on such speech.
  \item \textbf{No translations.} The transcribers' guide asks for a French
    translation of each sentence, but the exported data contain none, so the
    corpus does not support speech translation as it stands. About half of the
    recordings answer a written French sentence, which gives a French source
    text for them.
  \item \textbf{Speaker identifiers are sessions.} A person who recorded in
    several sessions holds several identifiers, so splits are disjoint on the
    identifier, not necessarily on the person. Contributions are also very
    uneven: the median identifier holds 1.2 minutes of audio.
  \item \textbf{Shared annotators.} The annotators of the test set also
    transcribed training data, and a single linguistic supervisor settled the
    language questions of the whole project.
  \item \textbf{Unversioned normalization.} The normalization script has no
    version number yet.
  \item \textbf{Reproducibility.} The data are not public at the time of
    writing, so the audit cannot yet be reproduced outside the project.
\end{itemize}

\subsection{Considerations for users}

\paragraph{Tonal noise is a property to measure, not to hide.} The audit shows
that tone is both the most valuable and the least consistent layer of the
transcriptions. A benchmark that ignored this would reward systems for
imitating annotators. We therefore separate the roles of the data: noisy tone
in training is part of the task, while the test set must follow one written
convention. The planned double annotation will give the human ceiling against
which tone error rates can be read.

\paragraph{Scale and annotation serve different purposes.} The untranscribed
majority of the corpus is useful on its own for adapting self-supervised
encoders. The tone-marked transcriptions make it possible to compare tonal modeling
strategies on one language with enough data to separate them. The unreviewed transcriptions offer a
realistic setting for learning from unreliable labels, which is the normal
condition of low-resource annotation.

\paragraph{Three ways to model tone.} We expect users to try three:
writing tone in the output vocabulary, with a recognizer that predicts base
letters and combining tone marks directly; adding an auxiliary tonal head on
the encoder, trained jointly with a tone-free recognizer; or restoring tone
marks after recognition, from text alone or from text and acoustic tone
predictions. A text-only restorer applied to the tone-free references gives the
share of tone that is predictable without audio. That figure is the floor that
any acoustic tonal model must beat, and it should be reported with every
tonal result.

\paragraph{Guided speech has a cost for evaluation.} Guided description made
large-scale collection of natural speech feasible, as in other recent African
corpora. It also produces repeated sentence frames, and scores on a naive
split overstate generalisation. Any future split of this corpus should keep
the near-duplicate filtering of Section~\ref{sec:splits}.

\paragraph{Recognition data are not synthesis data.} The corpus tolerates
variability that speech synthesis does not: free phrasing, uneven tone
marking and missing punctuation. Using it for synthesis requires a dedicated
sub-corpus with few speakers, strict verbatim transcription and double
annotation of tone, which is planned as separate work.

\paragraph{Services that handle numbers and names need their own tests.}
Language-model decoding can replace uncertain acoustic output with fluent but
wrong text. Anyone building services around numbers, names or amounts should
report entity-level accuracy next to word error rate.

\paragraph{The method may transfer within the Gbe cluster.} The normalization
rules, the tone-aware metrics and the audit procedure depend on properties
that Fongbe shares with related languages such as Ewe and Gen.

\subsection{Ethical considerations}
\label{sec:ethics}

All speakers and annotators took part voluntarily and gave informed consent to
the recording, transcription and research use of their speech.

Voice is personal data. Speakers are identified only by pseudonymous
identifiers, and metadata are limited to coarse categories. Released speech
could still be misused, for example for voice imitation, and the licence and
data card will state the permitted uses.

Recognizers trained on this corpus will still make errors on tone, numbers and
names. They should not be used without human confirmation in emergency,
payment or health services.

Finally, an annotation protocol for a language whose written norms are still
in flux is a form of language planning. The conventions used here were set for
engineering reasons and are submitted to linguists and speakers for revision.

\section{Conclusion}
\label{sec:conclusion}

We presented a Fongbe speech dataset of about 695 hours, with tone-marked
transcriptions for about 351 hours, of which 159 are validated by a second
person. It is, to our
knowledge, the largest speech resource for the language and the first built to
study its tone at scale. We described how it was collected, transcribed and
normalized, and we measured the consistency of its tonal annotation instead of
assuming it.

The audit found that, before review, a quarter of word forms occurred with
several tonal spellings and annotators differed systematically in how densely
they marked tone. Review narrowed the gap without closing it, and more than a
third of the unreviewed utterances changed. These findings shaped the protocol we propose for using the data:
splits disjoint on the speaker identifier and deduplicated, a test set to be
harmonised under one written convention, and metrics that score tone
explicitly.

Two steps follow. The first is the public release of the data with its
convention note, datasheet and scoring script. The second is Fon-Eval, a
benchmark built on the harmonised test set once it exists, with the baselines that this paper
leaves out.

\subsection{Acknowledgements}
\label{sec:acknowledgements}

This work was carried out within {\it J’aime Ma Langue}, a national programme for
Beninese languages run by the Institute for Inclusive Digital Africa (IIDiA), through
its Regional Lab, in partnership with the Beninese Agency for Information Systems and Digital
Affairs (ASIN) and under the authority of the Ministry of Digital Affairs of Benin. We thank the Gates Foundation for its financial support.
We also thank the 2,420 contributors who recorded their voices, the annotators and
27 validators who transcribed and checked the recordings, and the linguists who reviewed the transcription conventions. We thank ASIN for its support in running
the collection platform. Finally, we thank Digital Umuganda for providing the collection platform, and ASIN for its support in running it. The views expressed are those of the authors.

\bibliographystyle{plainnat}
\bibliography{references}



\end{document}